\documentclass[
  reprint,
  amsmath,
  amssymb,
  aps,
  superscriptaddress
]{revtex4-2}

\usepackage{graphicx} 
\usepackage[T1]{fontenc}
\usepackage[usenames,dvipsnames]{xcolor}
\usepackage{hyperref}
\hypersetup{hidelinks}

\begin{document}
\newcommand{ \mrm }[1]{\mathrm{#1}}
\newcommand{ \tb  }[1]{\textbf{#1}}
\newcommand{ \be }{\begin{equation}}
\newcommand{ \ee }{\end{equation}}
\newcommand{ \la }{\langle}
\newcommand{ \ra }{\rangle}
\newcommand{ \Fig }{Figure }
\newcommand{ \Figs }{Figures }
\newcommand{ \Eq  }{Eq.}
\newcommand{ \SI  }{Supplementary Information}
\newcommand{ \chitwo }{$\chi^{(2)}$}
\newcommand{ \Imchitwo }{Im$\chi^{(2)}$}
\newcommand{ \ImchitwoR }{Im$\chi^{(2),\mrm{R}}$}
\newcommand{ \cm }{cm$^{-1}$}
\newcommand{ \tm }[1]{\text{#1}}

%

\title{Molecular Origins of the Intermolecular Vibrational Sum-Frequency Generation Spectrum at the Air--Water Interface Revealed by Instantaneous Normal Mode Analysis}
\author{Masaki Kondo}
\affiliation{Department of Chemistry, Faculty of Science and Technology, Keio University, 3-14-1 Hiyoshi, Kanagawa 223-8522, Japan.}

\author{Taichi Inagaki}
\email{taichi.inagaki@keio.jp}
\affiliation{Department of Chemistry, Faculty of Science and Technology, Keio University, 3-14-1 Hiyoshi, Kanagawa 223-8522, Japan.}

\author{Miho Hatanaka}
\affiliation{Department of Chemistry, Faculty of Science and Technology, Keio University, 3-14-1 Hiyoshi, Kanagawa 223-8522, Japan.}
\affiliation{Institute for Molecular Science, Okazaki, Aichi 444-8585, Japan.}

 \begin{abstract}
 The low-frequency vibrational sum-frequency generation (SFG) spectrum of 
 the air--water interface reflects the intermolecular vibrational motions of 
 interfacial water, yet the molecular origins of its spectral features remain 
 poorly understood.
 Here, we investigate these origins using instantaneous normal mode analysis 
 combined with molecular dynamics simulations. 
 The calculated SFG spectrum shows the negative librational band 
 ($\sim$400--950 \cm), including the prominent peak at 825 \cm{} and 
 the shoulder at 435 \cm, as well as the positive peak at $\sim$95 \cm.
 Spectral decomposition reveals that the 825 \cm{} peak is dominated by
 intermolecular rotational correlations, whereas the 435 \cm{} shoulder arises 
 mainly from rotational self-correlations. 
 The 95 \cm{} peak arises from a delicate balance among contributions involving 
 translational and rotational motions and their correlations.
 The 825 \cm{} peak appears at a higher frequency than the corresponding 
 bulk-water infrared peak at 660 \cm. 
 This high-frequency shift reflects long-range intermolecular correlations 
 extending to at least 13 \AA{} rather than local stiffening of molecular motions.
 Furthermore, we identify the molecular environments contributing to 
 these spectral features.
 The orientation-resolved analysis reveals the orientation dependence
 of the spectral sign at the per-molecule level, 
 while population weighting can still influence the net spectral sign
 particularly at 95 \cm, where it is sensitive to the H-up/H-down population balance.
 Our results provide molecular-level insights into the intermolecular vibrational 
 SFG spectrum, which will aid the interpretation of future experimental spectra 
 and advance our understanding of intermolecular vibrational dynamics 
 at the air–water interface. 
  \end{abstract}

  \maketitle








\section{Introduction}
The physical and chemical properties of liquid water are strongly 
influenced by its complex hydrogen-bond (HB) network. 
The collective dynamics of this network govern important processes 
such as solvation, vibrational energy relaxation, and charge transport.
\cite{Tanaka19876128,Laage2011,Nicodemus2011,Ali2013}
These collective HB-network dynamics are closely related to intermolecular 
vibrational motions.
In bulk water, three primary modes have been identified:\cite{Kauzmann_book}
(i) the libration mode ($\sim$400--1000 \cm), arising from hindered 
rotational motions within the HB network; 
(ii) the O$\cdots$O stretching mode ($\sim$200 \cm), associated with 
the expansion and contraction of HBs; 
and (iii) the O$\cdots$O$\cdots$O bending mode ($\sim$50 \cm), 
reflecting fluctuations in HB angles. 
These intermolecular vibrational motions have been 
extensively investigated, and their principal spectral features and 
broad assignments in bulk water are now well established.
\cite{Yagasaki2013,Perakis2016}

When water forms an interface with another phase, the three-dimensional 
HB network is inevitably disrupted. 
As a result, interfacial water molecules experience a distinct environment 
with reduced HB coordination, leading to structural and dynamical properties 
that differ substantially from those in the bulk. 
Despite extensive studies of intermolecular vibrations
in bulk water, their behavior at interfaces remains far less understood. 
In particular, it remains unclear how the anisotropic and heterogeneous 
interfacial environment modifies intermolecular interactions and 
the associated collective vibrational motions. 
Addressing this issue is essential for understanding interfacial phenomena 
at the molecular level. 
Among various systems, the air–water interface serves as an ideal model 
because it is the simplest and most ubiquitous aqueous interface. 
Elucidating the intermolecular vibrational motions at this interface 
can provide a fundamental basis for understanding the mechanisms of 
interfacial chemical reactions.
\cite{Brookes2025,RuizLopez2020,Limmer2024,Ishiyama2022}

To investigate these intermolecular vibrational motions at the air–water interface, 
interface-selective vibrational sum-frequency generation (SFG) spectroscopy 
provides a powerful experimental approach. 
\cite{Review_Shen,Review_Tahara,Morita_SFG_book}
It selectively probes vibrational motions of molecules in the interfacial region,
where inversion symmetry is broken. 
In recent years, advances in ultrafast laser technology, terahertz sources, 
and detection techniques have extended nonlinear vibrational spectroscopy 
into the terahertz and far-infrared regions, 
enabling spectroscopic investigation of intermolecular vibrational motions.
\cite{Kameyama20243978,Savolainen2013,Novelli2020} 
Among the intermolecular modes, the libration is of particular interest 
because it directly reflects the rotational constraints imposed by the HB network.
In a pioneering experimental study, Tong et al. achieved the first observation of 
the libration mode at the air–water interface using homodyne SFG spectroscopy.\cite{Tong2016} 
They found that the interfacial libration peak appears at approximately 834 \cm{}, 
reporting a significant high-frequency shift compared with the libration frequency 
observed for bulk water in infrared (IR) spectroscopy ($\sim$670 \cm).
Based on this result, they proposed an intriguing interpretation: 
the rotational potential of interfacial molecules is stiffer than 
that in the bulk, suggesting that the termination of the HB network 
may strengthen their rotational constraints.

From a theoretical and computational perspective, 
heterodyne SFG spectra have been calculated by several groups 
prior to their experimental realization.
Khatib and coworkers calculated the SFG spectrum using the time correlation 
function (TCF) method based on classical molecular dynamics (MD) simulations.\cite{Khatib2016}
They showed that the calculated spectrum is highly sensitive to the choice of spectroscopic model.
The SFG spectrum calculated using the ab initio MD by Liang et al. showed 
a qualitatively similar shape to that obtained based on the most reliable model
of Khatib et al.\cite{Liang2019,Khatib2016}
More recently, Dan et al. investigated the anisotropy of intermolecular interactions 
at the interface using terahertz SFG calculations with a polarizable water model 
and linked the librational spectral features to the heterogeneity 
of the interfacial HB network.\cite{Dan2025}
Additionally, Zheng et al. investigated contributions beyond the electric-dipole
approximation, including electric quadrupole and magnetic dipole terms, 
and showed that these contributions are important for interpreting 
the librational SFG response.\cite{Zheng_2026}
Regarding the comparison with the experimental results, 
these theoretical studies have generally placed the libration peak 
in the $\sim$600–800 \cm{} range.\cite{Liang2019,Khatib2016,Dan2025,Zheng_2026} 
Although the predicted libration peak frequency varies with the theoretical 
framework employed, it generally remains relatively close to the bulk-water value, 
consistent with a liquid-like rather than a rigid, ice-like interfacial environment.
Moreover, computational studies of other systems with disrupted HB networks, 
including water nanodroplets and water at solid interfaces, have reported 
softened librational motions relative to bulk water.\cite{Chen2025,Maurya2021,Inagaki2023}  
Taken together, the available computational results indicate that the molecular origin 
of the experimentally observed high-frequency shift of the interfacial libration 
has not yet been fully established.

More fundamentally, it remains insufficiently understood which specific interfacial motions
and molecular orientations give rise to the observed spectral features. 
Such molecular-level assignment is challenging 
because intermolecular vibrational motions are coupled through intermolecular interactions 
and can involve correlated motions of multiple molecules.\cite{Cho1994} 
As a result, a direct correspondence between a spectral feature and a specific molecular 
environment or motion is less straightforward.
This contrasts with the case of the more localized intramolecular OH-stretching 
vibrations, for which well-established correlations exist between the spectral 
sign and the net orientation of interfacial OH groups, 
as well as between the vibrational frequency and the local hydrogen-bonding environment.
\cite{Review_Shen,Nihonyanagi2009}
Furthermore, it remains unclear to what extent the observed SFG response is dominated 
by localized motions of individual molecules at the topmost surface 
or by broader collective and delocalized motions mediated by the HB network.
Notably, an early theoretical study by Perry et al. reported that the motions 
responsible for the SFG response in the intermolecular vibrational region are 
localized.\cite{Perry2005}
Therefore, elucidating the intermolecular vibrational motions 
underlying the interfacial response and establishing molecular-level assignments 
of the spectral features are essential for interpreting low-frequency SFG spectra 
and, more broadly, for understanding intermolecular vibrational dynamics 
at aqueous interfaces.

In this work, we aim to establish a molecular-level interpretation 
of the intermolecular vibrational SFG spectrum of the air–water interface.
Specifically, we investigate the structure and intermolecular vibrational 
motions of interfacial water in comparison with those in the bulk, 
and clarify how these features of interfacial water are manifested 
in the SFG spectrum. 
To achieve this, we employ instantaneous normal mode (INM) analysis, 
which enables detailed decomposition of the SFG spectrum and 
direct identification of the vibrational motions underlying individual 
spectral features.
We apply this INM analysis to a simple slab model representing the air–water interface. 
First, we revisit the depth-dependent variations in HB patterns and 
molecular orientations to characterize the interfacial environment.
Next, through vibrational density of states (VDOS) analysis, 
we examine how the vibrational motions of interfacial water differ from those in the bulk. 
These structural and dynamical insights provide the basis for the spectroscopic analysis.
Subsequently, we calculate and decompose the SFG spectrum to clarify 
how molecular motions and intermolecular correlations give rise to its spectral features. 
Finally, we identify specific molecular environments contributing to each spectral feature 
and clarify how molecular orientation is related to the sign of the corresponding SFG response, 
thereby providing a molecular-level assignment of the intermolecular vibrational SFG spectrum.

\section{Computational Methods}
\subsection{Molecular Dynamics Simulation}
To sample molecular configurations for the subsequent INM analysis,
MD simulations of the air--water interface were performed 
using the LAMMPS software package.\cite{lammps2022}
The interfacial system was modeled in a rectangular simulation cell 
(31.04$\times$31.04$\times$62.09 \AA$^3$) containing 1000 water molecules 
and a vacuum region, with periodic boundary conditions applied in all directions. 
The $Z$-axis was oriented normal to the Gibbs dividing surface along the longest dimension (62.09 \AA).
Equations of motion were integrated using the velocity Verlet algorithm with a 1 fs time step.
Water molecules were described by the TIP4P/2005 model,\cite{TIP4P2005}
which has been widely employed for both bulk and interfacial systems.
\cite{TIP4P2005_ex1,TIP4P2005_ex2,TIP4P2005_ex3,TIP4P2005_ex4} 
The rigid molecular geometry was maintained using the SHAKE algorithm. 
Short-range nonbonded interactions, including Lennard-Jones and electrostatic terms, were truncated 
at 14.0 \AA.
Long-range electrostatic interactions were accounted for using 
the particle-particle particle-mesh method.\cite{PPPM}
Following a 10 ns equilibration run in the \textit{NVT} ensemble, 
we performed a 10 ns production run in the same ensemble, 
where configurations were saved every 2 ps for the subsequent INM analysis.
The temperature was maintained at 300 K using a Nos\'e-Hoover chain thermostat\cite{Nose,Hoover} 
with a chain length of three.
For comparison, a bulk water simulation was also carried out using a cubic box
(31.04$\times$31.04$\times$31.04 \AA$^3$) for 2 ns under identical simulation conditions. 

\subsection{Instantaneous Interface}
In this study, we defined the depth from the interface using an instantaneous 
interface\cite{Willard2010} instead of the conventional Gibbs dividing surface. 
This successfully accounts for the inherent fluctuations and roughness of 
the liquid surface.\cite{Willard2010,Odendahl_rho_theta}
The instantaneous interface is defined as the surface where the coarse-grained local density 
reaches half of the bulk value ($\rho_{\mrm{bulk}}$ $\sim$0.0333 molecules/\AA$^3$). 
The instantaneous local density $\rho$ at position $\tb{r}$ and time $t$ is given by
\be
\begin{aligned}
\label{eq:rho}
 \rho(\tb{r},t; \xi, r_t) &= (2\pi\xi^2)^{-\frac{3}{2}} \sum_i^N 
		  \Biggl[ \exp\left(-\frac{|\tb{r}-\tb{r}_{i\mrm{O}}(t)|^2}{2\xi^2}\right) \\
		&\qquad - \exp\left(-\frac{r_t^2}{2\xi^2}\right) \Biggr] ,
\end{aligned}
\ee
where $\tb{r}_{i\mrm{O}}$ and $N$ denote the position of the oxygen atom of molecule $i$
and the total number of molecules in the system, respectively.
The parameters $\xi$ and $r_t$ represent the coarse-graining length and the truncation distance,
which were set to $\xi = 2.4$ \AA \ and $r_t = 7.2$ \AA \ following Willard and Chandler.\cite{Willard2010}
In evaluating the summation in \Eq{} \eqref{eq:rho}, molecules located farther than
$r_t$ from point $\tb{r}$ were excluded.
The instantaneous local density was evaluated on a 32 $\times$ 32 $\times$ 25 grid 
around the upper interface, with a grid spacing of 0.97 \AA{} in all directions.
At each ($X$, $Y$) grid point, the $Z$-coordinate at which the local density reached 
half of the bulk value was determined by linear interpolation between adjacent grid 
points along the $Z$ direction. 
The resulting set of points defines the instantaneous interface.

The depth $d$ of molecule \textit{i} was defined by
\be
 \label{eq:depth}
 d_i(t) = \left[ \tb{s}_i(t) - \tb{r}_{i\mrm{O}}(t) \right] \cdot \tb{n}_i(t),
\ee
where $\tb{s}_i$ is the point on the interface closest to $\tb{r}_{i\mrm{O}}$ and
$\tb{n}_i$ is the unit vector normal to the interface at $\tb{s}_i$, 
oriented toward the vapor phase.
According to \Eq{} \eqref{eq:depth}, a negative (positive) value of $d_i$ indicates 
that molecule $i$ lies on the vapor (bulk liquid) side of the interface.
Based on the structural analysis presented in Section \ref{sec:structure}, 
molecules with $d \le$6 \AA{} were classified as interfacial molecules.
We denote the number of interfacial molecules per interface as $N_{\mrm{int}}$.
For the subsequent SFG analysis, only the interface on the positive-$Z$ side 
of the slab was considered.

\subsection{INM-Based SFG Spectrum Analysis}
The SFG spectrum is described by the second-order nonlinear susceptibility \chitwo,
which contains resonant and non-resonant contributions.
Heterodyne detection provides access to the complex \chitwo;
\cite{Review_Shen,Review_Tahara,Morita_SFG_book}
we focus on the imaginary part of the resonant contribution, \ImchitwoR.
Here, we employed INM analysis to evaluate \ImchitwoR{}
and construct the vibrational SFG spectra.
Specifically, we consider the \textit{YYZ} component of \ImchitwoR, 
corresponding to the SSP polarization combination, 
which is given by\cite{Perry2003,Perry2005}
\be
 \label{eq:chi2}
 \begin{aligned}
  \mrm{Im} \chi^{(2),\mrm{R}}_{YYZ}(\omega) &= \frac{\pi}{\omega} 
	      \Biggl \la \sum_m^{6N} 
		  \left( \frac{\partial \Pi_{YY}}{\partial q_m} \right)_{\tb{R}_0}
		  \left( \frac{\partial M_{Z}}{\partial q_m} \right)_{\tb{R}_0} \\
		  &\qquad \times 
		  \delta(\omega - \omega_m(\tb{R}_0))
		  \Biggr \ra,
 \end{aligned}
\ee
where $\Pi_{YY}$ and $M_{Z}$ denote the \textit{YY} component of 
the polarizability and the \textit{Z} component of the dipole moment of 
the interfacial system, respectively, and $N$ denotes the total number of molecules 
in the simulation system.
Since the present system consists of rigid water molecules,
each molecule has three translational and three rotational degrees of freedom.
Thus, the entire system has a total of $6N$ degrees of freedom.
$q_m$ and $\omega_m$ represent the $m$-th instantaneous normal mode coordinate
and its frequency, respectively.
The angle brackets denote the ensemble average taken over the instantaneous 
configurations $\tb{R}_0$.
Note that, for notational simplicity, the superscript $R$ and the subscript $YYZ$
in Im$\chi^{(2),\mrm{R}}_{YYZ}$ may be omitted when no ambiguity arises.

The instantaneous normal modes were obtained by diagonalizing Hessian matrices 
for 5000 and 1000 snapshots sampled from the slab and bulk MD simulations, 
respectively.\cite{Cho1994}
Using the mass-weighted translational and rotational coordinates of $N$ molecules,
$\eta_{i\kappa}$ ($i=1, \cdots,  N$, $\kappa = 1, \cdots, 3$ for translations and 
$\kappa = 4, \cdots, 6$ for rotations), as the basis, 
we constructed a $6N \times 6N$ Hessian matrix for each snapshot.
Its elements are given by the following expression:
\be
 H_{i\kappa,j\nu}(\tb{R}_0) = \left. \frac{\partial^2 V}{\partial \eta_{i\kappa} \partial \eta_{j\nu}} 
		     \right|_{\boldsymbol{\tb{R}}_0},
\ee
where $V$ denotes the intermolecular potential energy based on the TIP4P/2005 water model.
For the molecular degrees of freedom, we defined the molecular-fixed 
$z$-axis along the bisector of the HOH angle, 
the $x$-axis within the molecular plane and perpendicular to the $z$-axis, 
and the $y$-axis normal to the molecular plane (see Figure \ref{figS:molframe}).
Diagonalization of the Hessian matrix yields the orthogonal matrix $\tb{U}(\tb{R}_0)$ that 
transforms the molecular configuration $\boldsymbol{\eta}$ into instantaneous normal modes $\tb{q}$
\be
 q_m = \sum_{i}^{N} \sum_{\kappa}^{6} U_{m,i\kappa}(\tb{R}_0)(\eta_{i\kappa} - \eta_{0,i\kappa})
\ee
and the corresponding mode frequencies $\omega_m$
\be
\begin{aligned}
 \omega_m^2(\tb{R}_0) &= \sum_{i}^{N} \sum_{\kappa}^{6} \sum_{j}^{N} \sum_{\nu}^{6} \\
		      &\qquad \times U_{m,i\kappa}(\tb{R}_0) H_{i\kappa,j\nu}(\tb{R}_0) U_{m,j\nu}(\tb{R}_0).
\end{aligned}
\ee
$\eta_0$ represents the mass-weighted coordinates corresponding to a configuration $\tb{R}_0$.
Only modes with positive Hessian eigenvalues were included in the spectral analysis; 
modes with negative eigenvalues, corresponding to imaginary frequencies, were excluded.
In this study, we calculated the derivatives of the total polarizability $\Pi$ and
dipole moment $\bf{M}$ in Eq. \eqref{eq:chi2} with respect to the normal mode 
coordinate $q_m$ directly via numerical differentiation.
The details are described in \SI.
The SFG spectra were accumulated using a frequency bin width of 10 \cm, 
without additional spectral broadening.

While previous studies have employed TCFs to calculate and analyze \Imchitwo{} 
spectra,\cite{Khatib2016,Liang2019,Dan2025} this study utilizes INM analysis, 
which offers several advantages.
The most significant benefit is the straightforward spectral decomposition. 
We can examine the inherently global, collective intermolecular vibrational motions
in terms of the local degrees of freedom of single-molecule translations and rotations.
In addition, we can decompose the spectral intensity at a specific frequency 
into contributions from static molecular environments, 
such as the HB patterns, molecular orientations,
and spatial positions relative to the instantaneous interface.
Such detailed analysis is expected to provide a molecular-level mapping  
between interfacial molecular environments and spectroscopic responses 
that remains elusive through conventional TCF-based methods.

Additionally, INM analysis does not require explicit time evolution. 
Consequently, spectra extending into the HB stretching and bending regions can be 
obtained without additional computational cost. 
These frequency regions would typically require long simulation times 
when calculated using TCF-based methods.
In this study, we present \Imchitwo{} spectra extending down to 
HB stretching and bending regions ($\sim$50--200 \cm), 
which lie below the libration region.  
Because the INM spectral analysis is based on an instantaneous harmonic representation, 
the calculated peak positions and intensities should be interpreted qualitatively. 
Nevertheless, previous studies of bulk-water IR and Raman spectra have shown that 
INM analysis reproduces the principal features of the intermolecular vibrational 
spectrum obtained from TCF-based methods.\cite{Ahlborn199910622,Tang2020}

\subsection{Model of Polarizability and Dipole Moment} \label{sec:mu_alpha}
To calculate Eq. (\ref{eq:chi2}), the total dipole moment and total polarizability 
of the system are required. 
In the calculation of IR and Raman spectra in the intermolecular vibrational 
region for bulk water systems, 
these quantities have often been approximated as the sum of point dipole moments 
and polarizabilities located at the centers of mass of individual molecules.\cite{Bosma19934413}
However, it has been suggested that such an approximation may not adequately capture 
the anisotropic electric field environments of interfaces.\cite{Khatib2016}
Therefore, in this study, we adopt the model proposed by Khatib et al., 
where point polarizabilities and dipole moments are assigned to individual atomic sites.\cite{Khatib2016}
For interfacial molecule $i$ $(= 1, 2, \cdots, N_{\mrm{int}})$,
we denote the polarizability and dipole moment at atomic site $a$
$(\in \{\mrm{O, H_1, H_2}\})$ by $\alpha_{ia}$ and $\mu_{ia}$, respectively.   
The total polarizability $\Pi$ and total dipole moment $\mathbf{M}$ 
of the interfacial system are then expressed as
\be
\Pi = \sum_{i}^{N_{\mrm{int}}} \alpha_i
    = \sum_{i}^{N_{\mrm{int}}} \sum_{a} \alpha_{ia} 
    = \sum_{i}^{N_{\mrm{int}}} \sum_{a} \left( \alpha_{ia}^{\mrm{mol}} + \alpha_{ia}^{\mrm{ind}} \right)\\
\ee
\be
\mathbf{M}  = \sum_{i}^{N_{\mrm{int}}} \mu_{i} 
   = \sum_{i}^{N_{\mrm{int}}} \sum_{a} \mu_{ia} 
   = \sum_{i}^{N_{\mrm{int}}} \sum_{a} \left( \mu_{ia}^{\mrm{mol}} + \mu_{ia}^{\mrm{ind}}\right).
\ee
The polarizability and dipole moment of molecule $i$ are simply denoted by $\alpha_i$ 
and $\mu_i$, respectively.
The superscript \textit{mol} denotes the molecular contribution in the gas phase
(i.e., the intrinsic single-molecule property in the absence of intermolecular interaction),
while \textit{ind} refers to the component induced via 
the extended dipole–induced–dipole mechanism through the interaction tensor $T_{ia,jb}$:
\be
 \label{eq:alpha_ind}
 \alpha_{ia}^{\mrm{ind}} = \alpha_{ia}^{\mrm{mol}} 
                           \sum_{j \neq i}^{N} \sum_{b} T_{ia,jb} \alpha_{jb}\\
\ee
\be
 \label{eq:mu_ind}
 \mu_{ia}^{\mrm{ind}} = \alpha_{ia}^{\mrm{mol}} \sum_{j \neq i}^{N} \sum_{b} T_{ia,jb} \mu_{jb}\\
\ee
\be
T_{ia,jb} = \frac{3\tb{r}_{ia,jb}\tb{r}_{ia,jb} - \tb{I}r_{ia,jb}^2}{r_{ia,jb}^5}.
\ee
Here, $\tb{r}_{ia,jb}$ is the vector connecting site $a$ of molecule $i$ and 
site $b$ of molecule $j$, $r_{ia,jb} = |\tb{r}_{ia,jb}|$ is the corresponding distance,
and $\tb{I}$ is the 3$\times$3 unit tensor. 
Note that no cutoff threshold was applied to $T_{ia,jb}$. 
While the induced terms in Eqs. \eqref{eq:alpha_ind} and \eqref{eq:mu_ind} are commonly solved self-consistently,\cite{Torii}
we employed a "one-shot" approximation, truncating at the first-order term, to reduce computational 
cost.\cite{Friedrich19902246,Saito1994}
The parameters for the molecular polarizabilities and dipole moments were taken from Ref.\cite{Khatib2016}.

In the present work, we focus on the molecular origins of the intermolecular vibrational
SFG spectrum within the dipole approximation. 
Although contributions beyond the electric-dipole approximation have been shown 
to influence the SFG response in this frequency region,\cite{Zheng_2026}
the molecular basis of the dipolar contribution itself remains incompletely understood. 
Therefore, establishing a molecular-level understanding of the spectrum 
within this widely adopted framework constitutes an important first step 
toward a comprehensive interpretation of interfacial intermolecular vibrations.

\section{Results and Discussion}
\subsection{Structure of Interfacial Water} \label{sec:structure}
\begin{figure}[h]
\centering
  \includegraphics[width=\columnwidth]{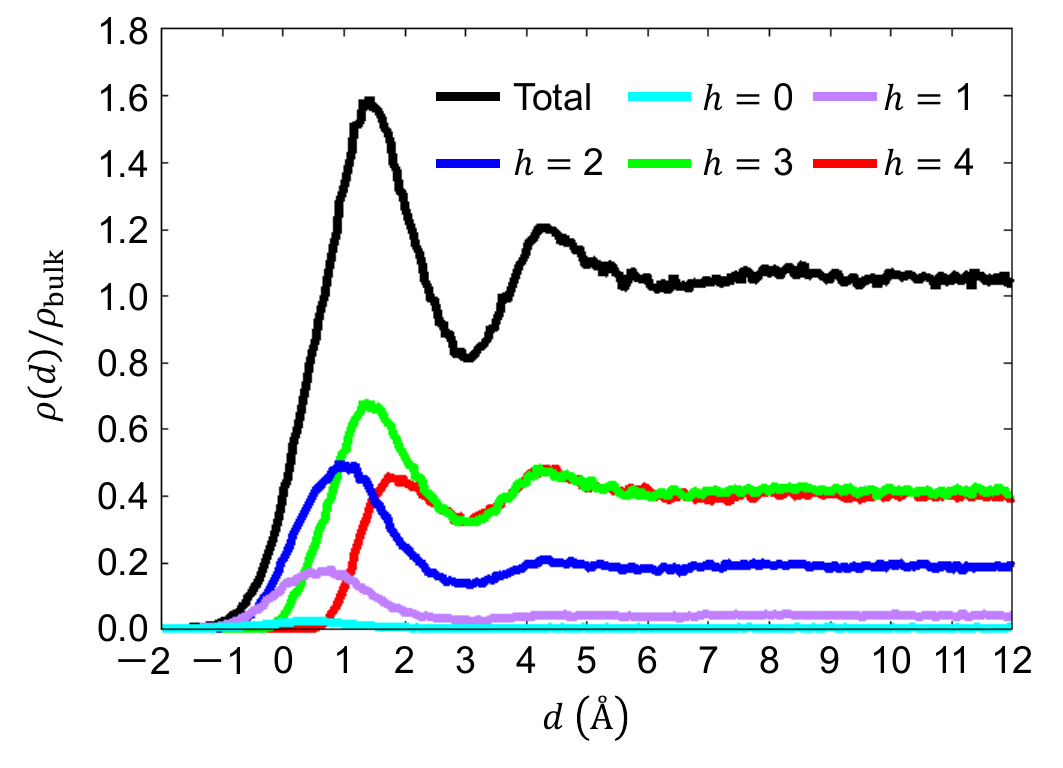}
  \caption{Density profiles of water as a function of the depth $d$ 
  from the instantaneous interface. 
  The total profile $\rho(d)$ for all water molecules is shown in black, 
  whereas the colored lines correspond to hydrogen-bond-resolved density profiles
  $\rho_{(h)}(d)$, where the legend numbers indicate the number of hydrogen bonds 
  ($h$ = 0 (cyan), 1 (purple), 2 (blue), 3 (green), and 4 (red)).
  All density profiles are normalized by the bulk liquid water density 
  $\rho_{\mrm{bulk}}$ (0.0333 molecules/\AA$^3$).
  A bin width of 0.05 \AA{} is used to calculate the density profiles.
  } \label{fig:rho_d} 
\end{figure}

First, we show the structure of water at the air--water interface, 
which serves as a foundation for understanding its dynamical properties and 
SFG spectrum. 
We begin with the density profile $\rho$($d$) as a function of the depth $d$ 
from the instantaneous interface, given by
\be
\rho(d) = \frac{1}{A} \left \langle \sum_i^N \delta(d - d_i) \right \rangle,
\ee
where $A$ is the area of the simulation box in the $XY$ plane.
The black line in Figure \ref{fig:rho_d} shows the density profile $\rho$($d$) 
normalized by the bulk density $\rho_{\mrm{bulk}}$.
We find that $\rho$($d$) has two peaks: 
the prominent peak at $d \sim$1.43 \AA{} with a long tail toward the vapor side 
and the modest peak at $d \sim$4.33 \AA. 
Between the two peaks, there is a minimum at $d$ $\sim$3.08 \AA. 
This oscillatory feature is consistent with the well-established layered 
structure of water at the air–water interface.\cite{Willard2010,Odendahl_rho_theta}
In addition, $\rho$($d$) essentially reaches the bulk value at $d$ $\sim$6 \AA. 
Therefore, the anisotropic interfacial region is found to extend 
to approximately 6 \AA{} from the instantaneous interface.

Figure \ref{fig:rho_d} also shows density profiles calculated for molecules 
with a given number of HBs $h$. 
This HB-resolved density profile $\rho_{(h)}$($d$) was defined as
\be
 \rho_{(h)}(d) = \frac{1}{A} \left \langle \sum_i^N \delta(d - d_i) \delta(h - h_i) \right \rangle, 
\ee
where $h_i$ denotes the number of HBs in molecule $i$.
Hydrogen bonds were identified according to the electronic structure-based 
$r$–$\psi$ definition with a natural bond orbital occupancy cutoff of 0.0085 proposed 
by Kumar et al.\cite{Kumar2007}
We find from the figure that the profiles depend strongly on the number of HBs. 
The populations of water molecules with one or two HBs (purple and blue lines, respectively) 
begin to increase just above the interface ($d \sim -1$ \AA). 
The peak of $\rho_{(1)}$($d$) occurs at $d$ $\sim$0.78 \AA, slightly on the vapor side 
of the $\rho_{(2)}$($d$) peak at $d$ $\sim$0.93 \AA. 
Subsequently, water molecules with three or four HBs are found, 
whose peaks are at $d$ $\sim$1.33 \AA{} and $\sim$1.78 \AA, respectively. 
This preferential population of water molecules with fewer HBs 
toward the vapor side is consistent with previous studies.\cite{Walker2006,Kessler2015} 
These various peaks constitute the first peak of the total density profile $\rho$($d$). 
In contrast to the first peaks, the minima and the second peaks appear
at nearly the same depth, regardless of $h$.

We next examine the depth-dependent molecular orientation of interfacial water.
The orientation was quantified using two angles, $\theta_{1,i}$ and $\theta_{2,i}$, 
formed between the two OH bond vectors (O$\rightarrow$H) of water molecule $i$
and the normal vector of the instantaneous interface $\tb{n}_i$ introduced in
Eq. \eqref{eq:depth}. 
These angles are illustrated in Figure \ref{figS:ori_def}. 
Since the two OH bond vectors are indistinguishable, 
we defined $\theta_1$ as the larger angle. 
The direction of the molecular dipole moment is determined by these angles: 
the dipole moment points toward the vapor side when $\theta_1$ + $\theta_2$ < 180$^{\circ}$ 
and toward the bulk side when $\theta_1$ + $\theta_2$ > 180$^{\circ}$ 
(see Figure \ref{figS:ori_def}).
The depth-resolved orientational distribution in the depth range $d_1 \le d < d_2$ 
was defined by the probability density function $P$($\theta_1$, $\theta_2$; $d_1$, $d_2$) 
as 
\be \label{eq:orient_dist}
\begin{aligned}
 P(\theta_1,\theta_2; d_1,d_2) &= \frac{1}{\langle N_p(d_1,d_2) \rangle}\Biggl \langle
				 \sum_{i}^{N_p(d_1,d_2)} \\
				 &\qquad \times \delta(\theta_{1,i} - \theta_1)
				              \delta(\theta_{2,i} - \theta_2)
                                                       \Biggr \rangle.
\end{aligned}
\ee
Here, $N_p(d_1, d_2)$ represents the number of molecules residing within 
the range $d_1 \le d < d_2$ in an individual simulation snapshot.

\begin{figure*}
\centering
  \includegraphics[width=\textwidth]{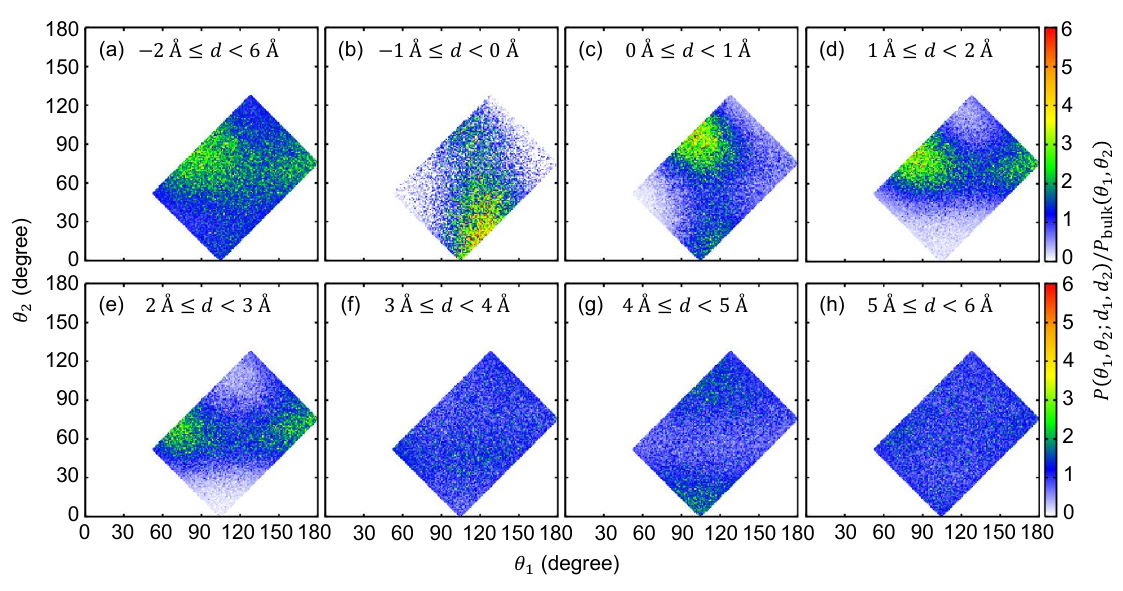}
  \caption{ Two-dimensional orientational distributions of water molecules 
  defined by angles $\theta_1$ and $\theta_2$ at different depths $d$:
  (a) $-$2 to 6 \AA, corresponding to the entire interfacial region considered here, 
  (b) $-$1 to 0 \AA{}, 
  (c)  0 to  1 \AA{}, 
  (d)  1 to  2 \AA{}, 
  (e)  2 to  3 \AA{}, 
  (f)  3 to  4 \AA{}, 
  (g)  4 to  5 \AA{}, and
  (h)  5 to  6 \AA{}. 
  A bin width of 1$^{\circ}$ is used for both $\theta_1$ and $\theta_2$.
  The distributions are normalized by the corresponding distribution 
  in the bulk region ($d$ $\sim$12 \AA).
  Note that, for visibility, panel (a) is plotted with a color scale ranging 
  from 0 to 4, whereas the other panels use the color scale shown on the right.
  } \label{fig:orientation} 
\end{figure*}

\begin{figure}
\centering
  \includegraphics[width=9cm]{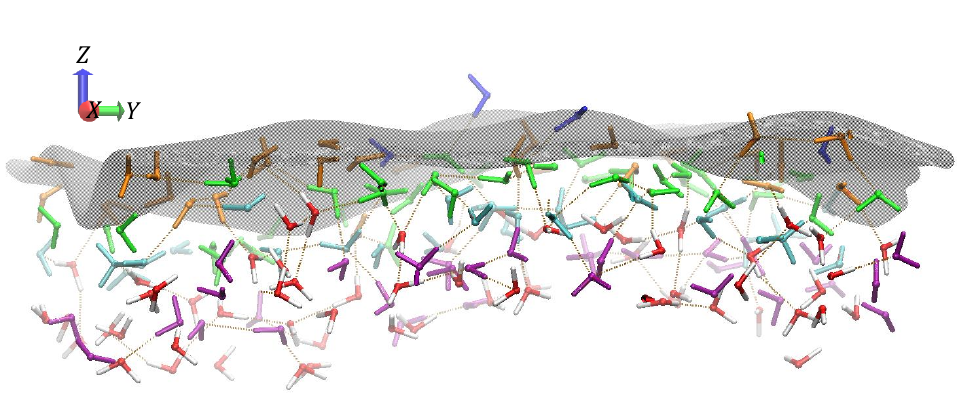}
  \caption{
   Representative snapshot of the air–water interface ($d$ < 6 \AA) illustrating 
   molecular orientations and the hydrogen-bond network. 
   The gray surface sheet represents the instantaneous interface. 
   Water molecules are colored according to their depth $d$: 
   blue for $-1$ \AA{}$ \ \le d < 0$ \AA, 
   orange for $0$ \AA{}$ \ \le d < 1$ \AA, 
   green for $1$ \AA{}$ \ \le d < 2$ \AA, 
   ice-blue for $2$ \AA{}$ \ \le d < 3$ \AA, 
   and purple for $4$ \AA{}$ \ \le d < 5$ \AA. 
   Molecules with $3$ \AA{}$ \ \le d < 4$ \AA{} and $d \ge 5 $\AA{} are shown 
   in the standard red-and-white colors. 
   Thin dashed lines indicate hydrogen bonds.
   Note that molecules with the same $Z$ coordinate can have different values of
   $d$, because $d$ is defined with respect to the instantaneous interface.
  } \label{fig:snapshot} 
\end{figure}

Figure \ref{fig:orientation} shows the depth-resolved orientational distributions 
of interfacial water molecules normalized by the nearly isotropic distribution 
of bulk water ($d \sim$12 \AA). 
To visualize the molecular arrangements underlying these distributions, 
a representative snapshot is shown in Figure \ref{fig:snapshot}.
We find that the interfacial water molecules are highly orientationally structured 
(Figure \ref{fig:orientation}a), and their orientational distributions vary 
with depth.
On the vapor side of the surface ($-$1 \AA{} $\le d <$ 0 \AA; Figure \ref{fig:orientation}b), 
the predominant peak at ($\theta_1$ $\sim$120$^{\circ}$, $\theta_2$ $\sim$30$^{\circ}$) 
corresponds to an H-up orientation, with one OH bond directed toward the bulk 
and the other toward the vapor (the blue molecules in Figure \ref{fig:snapshot}). 
In the next depth range (0 \AA{} $\le d <$ 1 \AA; Figure \ref{fig:orientation}c), 
most molecules adopt an orientation with both hydrogen atoms directed slightly toward 
the bulk ($\theta_1$ $\sim$ $\theta_2$ $\sim$110$^{\circ}$); 
molecules in this depth range are shown in orange in Figure \ref{fig:snapshot}.
At greater depth (1 \AA{} $\le d <$ 2 \AA; Figure \ref{fig:orientation}d), 
the distribution is dominated by an orientation nearly parallel to the interface
($\theta_1$ $\sim$ $\theta_2$ $\sim$90$^{\circ}$) together with an H-down orientation
($\theta_1$ $\sim$180$^{\circ}$, $\theta_2$ $\sim$80$^{\circ}$);
molecules in this range are shown in green in Figure \ref{fig:snapshot}. 
As we move to the next depth range (2 \AA{} $\le d <$ 3 \AA; Figure \ref{fig:orientation}e), 
while the H-down orientation persists, the parallel orientation shifts toward 
an H-up orientation ($\theta_1$ $\sim$ $\theta_2$ $\sim$70$^{\circ}$) 
different from that seen in the outermost interfacial region (Figure \ref{fig:orientation}b). 
Overall, these depth-dependent orientational distributions are consistent 
with previous studies of the air–water interface.\cite{Willard2010}

At still greater depths, although some degree of orientational anisotropy remains 
(e.g., 4 \AA{} $\le d <$ 5 \AA; Figure \ref{fig:orientation}g), 
the distribution gradually becomes isotropic, reaching an almost uniform state 
at a depth of $d$ $\sim$5--6 \AA{} (Figure \ref{fig:orientation}h). 
This boundary between the interface and bulk regions is consistent with that
estimated by the molecular density profile (Figure \ref{fig:rho_d}). 
Consequently, under the electric dipole approximation, water molecules within 
this anisotropic interfacial region ($d$ $\le$ 6 \AA), corresponding to 
approximately two molecular layers, can in principle contribute to the SFG signal.

The present orientational distributions suggest the following structural picture 
of the HB network at the interface.
In the central region of the interface (1 \AA{} $\leq d$ < 2 \AA; 
Figure \ref{fig:orientation}d), 
water molecules predominantly adopt orientations parallel to the interface 
($\theta_1 \sim \theta_2 \sim 90^{\circ}$).
Together with the high local density in this region (Figure \ref{fig:rho_d}), 
this orientational preference suggests the presence of a dense, laterally connected 
HB network within the interfacial plane. 
This network can also connect to water molecules in the upper ($d$ < 1 \AA) 
and lower ($d$ > 2 \AA) regions through HBs spanning different depths.
In these depth-spanning HBs, the parallel-oriented molecules in the central region 
are more likely to act as acceptors, 
whereas water molecules in the upper and lower regions 
(Figures \ref{fig:orientation}b, c, and e) can act as both donors and acceptors 
owing to the coexistence of H-up and H-down orientations in these regions.
This structural picture is consistent with previous studies of the interfacial 
HB network, particularly the presence of a surface-parallel HB network.
\cite{Kessler2015,Pezzotti_HBnetwork,Odendahl_rho_theta}

\subsection{Intermolecular Dynamics of Interfacial Water} \label{sec:vdos}

\begin{figure*}
\centering
  \includegraphics[width=19cm]{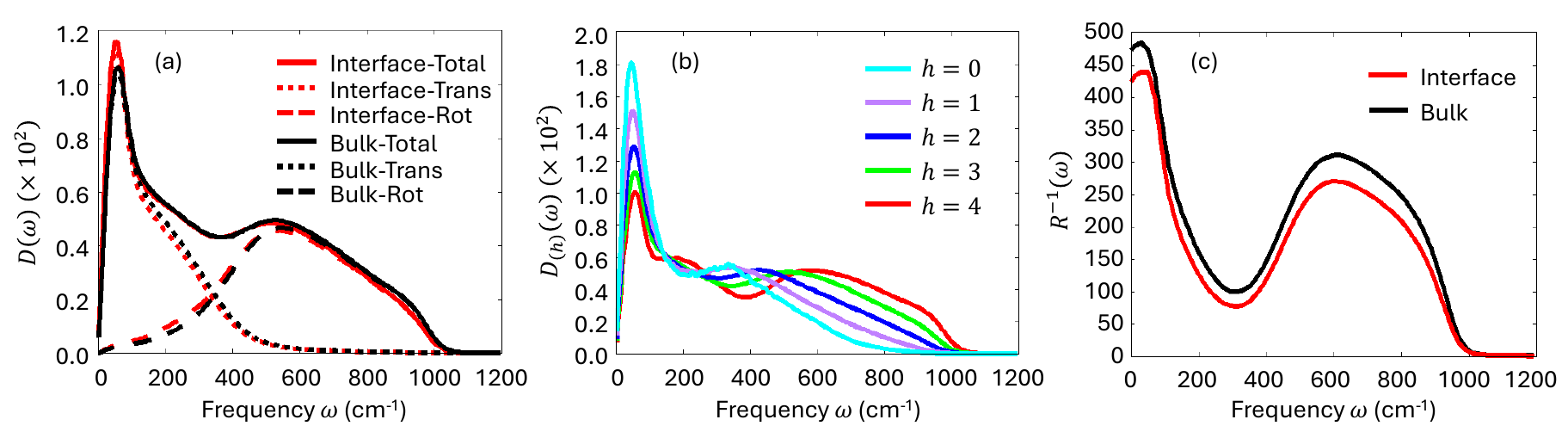}
  \caption{ (a) Total vibrational density of states $D(\omega)$ (solid lines) and 
  their translational (Trans, dotted lines) and rotational (Rot, dashed lines) 
  components for bulk (black) and interfacial (red) water molecules calculated by
  the INM method. 
  (b) Hydrogen-bond-resolved density of states $D_{(h)}(\omega)$,
  where $h$ denotes the number of hydrogen bonds.
  (c) Participation ratio $R^{-1}(\omega)$, which represents the number of molecules 
  participating in each instantaneous normal mode, for bulk (black) and 
  interfacial (red) water. 
  The participation ratio profiles show $R^{-1}(\omega)$ averaged within each 20 \cm{} bin.
  Note that imaginary-frequency modes are excluded in all panels.
  } \label{fig:vdos_ipr} 
\end{figure*}

Next, we examine the VDOS $D$($\omega$) of interfacial water 
to characterize its intermolecular dynamics.
The interfacial VDOS was calculated by weighting each normal mode 
according to the contribution of the interfacial molecules as follows:
\be
\begin{aligned}
 D(\omega) &= \frac{1}{\langle 6N_{\mrm{int}}\rangle } 
	     \Biggl \langle \sum_{m}^{6N} \sum_{i}^{N_{\mrm{int}}} \sum_{\kappa}^{6} \\
	     &\qquad \times \left( U_{m,i\kappa}(\tb{R}_0)\right)^2 \delta(\omega - \omega_m(\tb{R}_0))
	     \Biggr \rangle.
\end{aligned}
\ee
Here, $U_{m,i\kappa}$ represents the component of the $m$-th normal mode 
along the local degree of freedom $\kappa$ of molecule $i$. 
The sum of $(U_{m,i\kappa})^2$ over the interfacial molecules and their six degrees of 
freedom therefore gives the weight of each normal mode projected onto the interfacial 
molecular degrees of freedom.
The delta function was evaluated using frequency bins with a width of 5 \cm.
Figure \ref{fig:vdos_ipr}a shows the VDOS profiles of bulk water (black solid line)
and interfacial water (red solid line).
As established in previous studies,\cite{Stamper20223105,Yagasaki2011} 
the VDOS profile of bulk water exhibits a sharp peak near 60 \cm{} and a shoulder 
near 200 \cm, which are assigned to the HB bending and stretching modes, respectively. 
At higher frequencies, the broad librational band is observed around 400--1000 \cm. 
The peak near 520 \cm{} corresponds to hindered rotations about the $y$- and 
$z$-axes, while the shoulder near 940 \cm{} is assigned to that 
about the $x$-axis, in the molecular-fixed coordinate system.\cite{Yagasaki2011} 
Figure \ref{fig:vdos_ipr}a also presents the corresponding translational 
(dotted line) and rotational (dashed line) components, 
which contribute predominantly to the lower- and higher-frequency regions, 
respectively.\cite{Cho1994}

The interfacial VDOS retains these characteristic features.
However, it exhibits a slight overall shift 
toward lower frequencies compared with that of bulk water.
In the translational component, for example, the intensity at 60 \cm{} is 
enhanced, while the intensity around 200 \cm{} is diminished in the interfacial water 
relative to the bulk. 
Similarly, in the rotational component, the intensity around 200 \cm{} is enhanced, 
and the shoulder near 940 \cm{} is diminished. 
The enhancement of the rotational component around $\sim$200 \cm, 
where intermolecular translational HB-stretching motions contribute, 
suggests that these interfacial modes acquire a mixed 
translational-rotational character. 
The reduced and anisotropic HB constraints at the interface can facilitate 
such coupling, because in low-coordination environments, 
translational displacements can readily generate unbalanced forces and, 
consequently, torques on water molecules (Figure \ref{figS:trans_rot_coupling}). 
Taken together, these spectral changes indicate that the loss of HBs 
at the interface not only softens the intermolecular vibrational motions 
but also promotes a more mixed translational-rotational character 
of the HB-network modes in the $\sim$50--200 \cm{} region.

This relationship between the reduced number of HBs and the shift toward 
lower frequencies is demonstrated by the VDOS profiles 
resolved by the number of HBs, $D_{(h)}$($\omega$). 
The profile $D_{(h)}$($\omega$) was defined as
\be
\begin{aligned}
 D_{(h)}(\omega) &= \frac{1}{\langle 6N_h \rangle} \Biggl \langle 
			\sum_{m}^{6N} \sum_i^{N_{\mrm{int}}} \sum_{\kappa}^6 \\
		&\qquad \times (U_{m,i\kappa}(\tb{R}_0))^2  \\
		&\qquad \times \delta(h-h_i(\tb{R}_0))\delta(\omega - \omega_m(\tb{R}_0)) \Biggr \rangle,
\end{aligned}
\ee
where $N_h$ denotes the number of molecules forming $h$ HBs 
among the $N_{\mrm{int}}$ interfacial molecules.
Figure \ref{fig:vdos_ipr}b shows the $D_{(h)}$($\omega$) profiles, 
where the aforementioned relationship is clearly observed: 
as the number of HBs decreases, the HB-bending motions ($\sim$60 \cm) are enhanced, 
while the librational motions ($\sim$600--1000 \cm) are diminished. 
Given that the local HB environment varies with the depth from the instantaneous 
interface (Figure \ref{fig:rho_d}), the intermolecular dynamics are also 
expected to exhibit a strong depth dependence. 
Indeed, we calculated the depth-resolved VDOS profiles (Figure \ref{figS:vdos_d}),
and clarified how the vibrational features evolve across the interfacial region. 
These results indicate that the depth-dependent changes in the intermolecular 
vibrational dynamics are closely associated with variations in the HB environment 
near the interface.

To further characterize the intermolecular vibrational motions 
of interfacial water, we calculate the inverse participation ratio (IPR).\cite{Cho1994}
The IPR quantifies the degree of spatial delocalization of each vibrational motion 
and is given as
\be
\begin{aligned}
 R(\omega) &= \Biggl \langle 
                \sum_m^{6N} \sum_i^N 
		   \left( \sum_{\kappa}^6 (U_{m,i\kappa}(\tb{R}_0))^2 \right)^2 \\
		&\qquad \times \delta(\omega - \omega_m(\tb{R}_0))  
				  \Biggr \rangle.
\end{aligned}
\ee
For the slab system, the present IPR was not restricted to modes with significant 
contributions from interfacial molecules; 
therefore, comparisons with bulk water should be interpreted qualitatively.
Figure \ref{fig:vdos_ipr}c shows the participation ratio $R^{-1}(\omega)$, which 
corresponds to the number of molecules participating in the modes at a given frequency. 
To assess the spatial delocalization, we first examine $R^{-1}(\omega)$ for the bulk water
(black line in Figure \ref{fig:vdos_ipr}c). 
The large values of $R^{-1}(\omega)$ indicate that the corresponding vibrational 
modes are highly delocalized.
This interpretation is supported by the approximate scaling of $R^{-1}(\omega)$
with system size when compared with the literature value.
Specifically, while Cho et al. reported $R^{-1}(\omega)$ $\sim$80 for a 264-molecule 
system around 600 \cm,\cite{Cho1994} we obtained $R^{-1}(\omega)$ $\sim$310
for a system containing approximately four times as many molecules.
Turning to the slab system, the red line in Figure \ref{fig:vdos_ipr}c shows that 
$R^{-1}(\omega)$ is smaller than that in the bulk across the entire frequency range. 
This decrease in $R^{-1}(\omega)$ indicates that the vibrational motions 
at the interface are more localized. 
This result suggests that the disrupted HB network at the interface hinders 
the long-range cooperative motions observed in the bulk water. 
Consequently, the interfacial dynamics are also characterized by reduced vibrational 
delocalization associated with the disruption of the HB network at the interface.

\subsection{Intermolecular Vibrational SFG Spectrum} \label{sec:SFG}
\begin{figure}[h]
\centering
  \includegraphics[width=9cm]{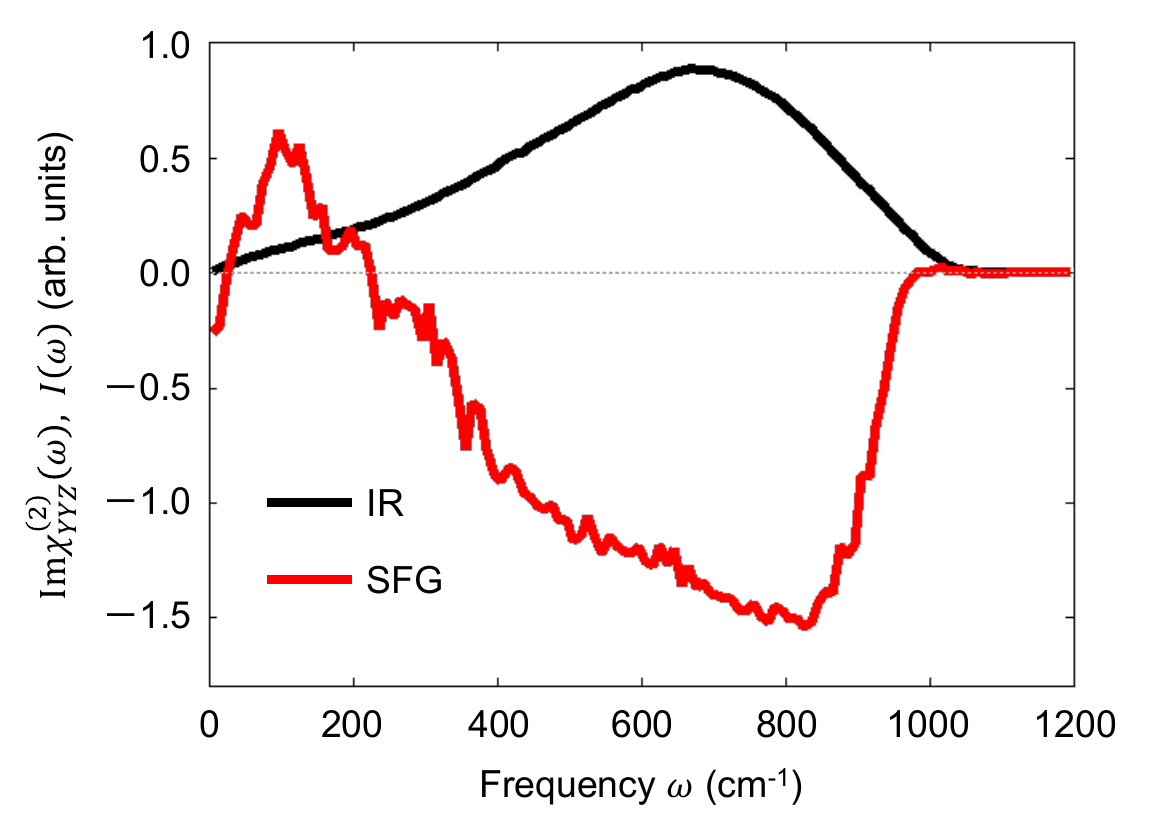}
  \caption{
   Intermolecular vibrational SFG spectrum of interfacial water 
   (\Imchitwo($\omega$), red line) and
   far-infrared absorption spectrum of bulk water ($I$($\omega$), black line) 
   calculated by the INM method.
   The latter absorption spectrum is calculated by the expression: 
   $I(\omega) \propto \langle \sum_m (\partial M_z/\partial q_m)^2 \delta(\omega - \omega_m) \rangle$.
   } \label{fig:SFG} 
\end{figure}

We now turn to the intermolecular vibrational SFG spectrum of interfacial water. 
Figure \ref{fig:SFG} (red line) shows the SFG spectrum \Imchitwo($\omega$) 
calculated using the INM method (Eq. \eqref{eq:chi2}). 
All spectra presented in this section were evaluated using a frequency bin width of 10 \cm.
The spectrum is characterized by a relatively sharp positive peak at $\sim$95 \cm{} 
and a broad, intense negative band spanning $\sim$400–950 \cm,
featuring the shoulder at $\sim$435 \cm{} and the dominant peak at $\sim$825 \cm. 
This broad negative librational feature obtained by the INM method agrees qualitatively 
with that in the SFG spectrum calculated using the TCF method by Khatib and coworkers.\cite{Khatib2016}

The calculated spectrum does not necessarily show a direct correspondence with 
the experimental SFG spectrum in the libration region reported by Tong et al.\cite{Tong2016}
This is because homodyne SFG measures an intensity proportional to the squared magnitude 
of the effective second-order susceptibility and 
therefore does not directly provide information on its sign or phase.
Nevertheless, the shift of the libration peak provides a basis 
for qualitative comparison between experiment and calculation.
Specifically, Tong et al. observed a significant blue shift of the libration peak 
(834 \cm) relative to the bulk IR peak (670 \cm).\cite{Tong2016}
This trend is consistent with our results: the SFG libration peak appears at 
$\sim$825 \cm, representing a pronounced high-frequency shift
relative to the IR peak at $\sim$660 \cm{} (black line in Figure \ref{fig:SFG}).

In the following, we focus on decompositions of the SFG spectrum into self and 
distinct correlations and into translational and rotational motions. 
Complementary analyses, including decomposition of the SFG spectrum into molecular 
and induced optical-response contributions and decomposition of the three 
representative spectral features into individual molecular-fixed translational 
and rotational degrees of freedom, are provided in Section \ref{secS:analyses} of 
Supplementary Information.

\begin{figure}[h]
\centering
  \includegraphics[width=9cm]{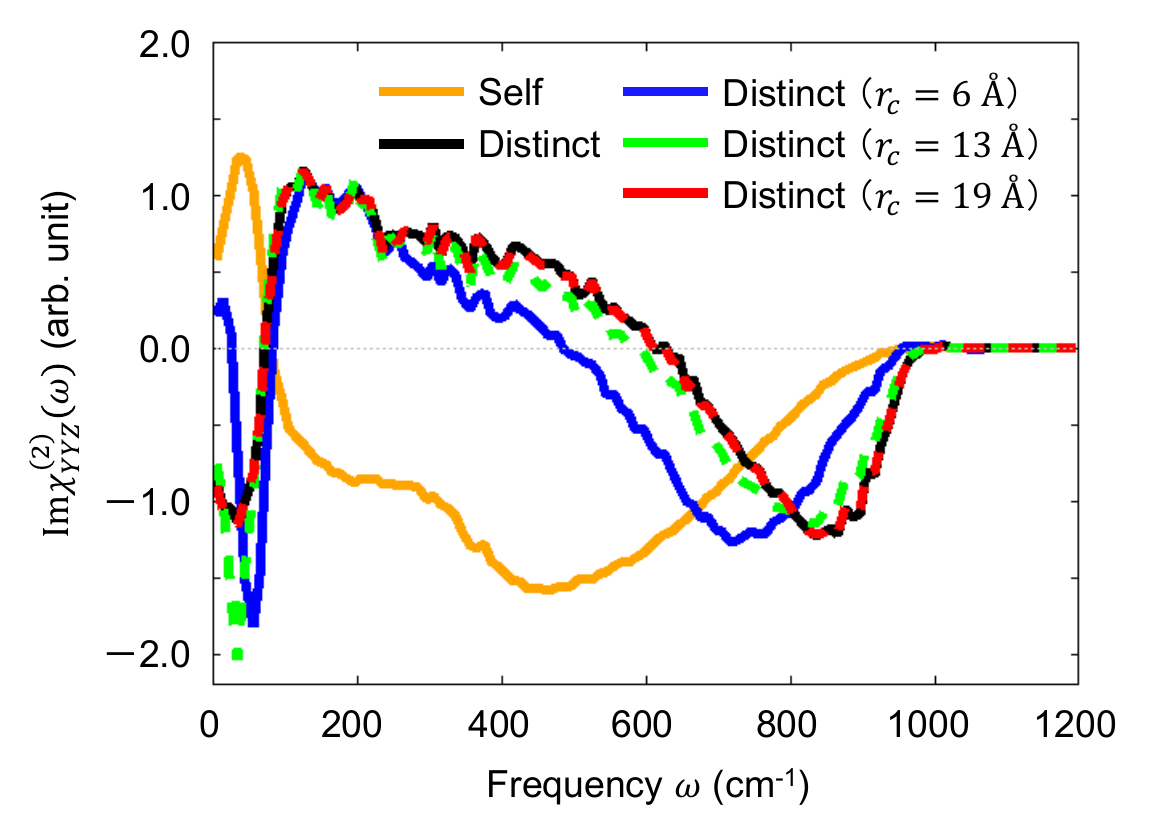}
  \caption{
   Contributions from the self and distinct correlations to the SFG spectrum, 
   shown in orange and black, respectively.
   Distinct-correlation components calculated with intermolecular 
   cutoff distances $r_c$ are shown in red ($r_c$ = 19 \AA), 
   green ($r_c$ = 13 \AA), and blue ($r_c$ = 6 \AA). 
   } \label{fig:SFG_self} 
\end{figure}

\textit{\textbf{Contributions from Self and Distinct Correlations.}}\\
To characterize the calculated SFG spectrum, we first decompose it into 
single-molecule (self) and intermolecular (distinct) correlation components. 
These components are represented by the first and second terms of Eq. \eqref{eq:self}, 
respectively:
\begin{align}
 \mrm{Im}\chi^{(2)}_{YYZ}(\omega) &= \frac{\pi}{\omega} \sum_m^{6N} \left \langle
	      \sum_i^{N_{\mrm{int}}}
	       \left( \frac{\partial \alpha_{YY,i}}{\partial q_m} \right)
	       \left( \frac{\partial \mu_{Z,i}}{\partial q_m} \right)
	       \delta(\omega - \omega_m) \right. \nonumber \\
	       &+  \left. \sum_i^{N_{\mrm{int}}}  \sum_{j\neq i}^{N_{\mrm{int}}}   
	       \left( \frac{\partial \alpha_{YY,i}}{\partial q_m} \right)
	       \left( \frac{\partial \mu_{Z,j}}{\partial q_m} \right)
	       \delta(\omega - \omega_m) \right\rangle.    \label{eq:self}
\end{align}
The self-correlation component (orange line in Figure \ref{fig:SFG_self}) 
captures fluctuations in the dipole moment and polarizability originating 
from individual molecular motions. 
As shown, the self component provides a substantial negative contribution 
to the SFG spectrum, with the prominent negative peak at 450 \cm{} and
the secondary negative peak around 190 \cm. 
The former peak gives rise to the shoulder in the total SFG spectrum at $\sim$435 \cm.
In the higher-frequency region beyond 500 \cm, this self component gradually diminishes.
From a spectroscopic viewpoint, the self-correlation spectrum 
can be interpreted as the VDOS weighted by the optical response properties 
(i.e., the transition dipole moment and polarizability) because it originates 
from single-molecule dynamics. 
Comparing these two spectral profiles reveals how the weighting properties 
modulate the VDOS to form the self component of the SFG spectrum. 
Specifically, due to weighting by the optical response properties, 
the libration peak of the self component is notably shifted to 
$\sim$450 \cm{} from the corresponding peak at 520 \cm{} in the VDOS profile. 
In the higher-frequency libration region, 
this weighting effectively attenuates the VDOS intensity. 
This peak shift and spectral attenuation suggest stronger optical-response 
weighting of the lower-frequency librational modes. 
This behavior may be associated with the larger rotational fluctuations of water 
molecules with fewer HBs.

The spectral feature at $\sim$200 \cm{} observed in the VDOS profile 
is also noticeable in the self component of the SFG spectrum. 
While our VDOS analysis (Figure \ref{fig:vdos_ipr}a) characterized this region as primarily 
translational, we found from Figure \ref{figS:self_trans.rot} that rotational 
degrees of freedom clearly contribute to the self component at this peak frequency.
Therefore, the 190 \cm{} peak in this spectrum arises from the significant 
amplification of a minor rotational component by the optical-response weighting. 
Similarly, at $\sim$60 \cm, a clear rotational contribution is observed
(Figure \ref{figS:self_trans.rot}), although it is canceled out by positive 
contributions including translational motions.
These observations demonstrate that even at the single-molecule level, 
the SFG spectrum can deviate substantially from the VDOS profile
due to weighting by the optical response properties.

On the other hand, the distinct-correlation component accounts for fluctuations arising 
from correlations between different molecules. 
As represented by the black line in Figure \ref{fig:SFG_self}, 
the distinct component exhibits a large positive peak around 100--500 \cm{} 
and a prominent negative peak around 600--900 \cm. 
At $\sim$100 \cm, the positive distinct contribution compensates for and outweighs 
the negative self contribution, giving rise to the positive peak in the total SFG spectrum.
At 850 \cm, where the self-correlation contribution is nearly negligible, 
the negative distinct component manifests directly as the peak of the total SFG spectrum. 
Therefore, the SFG peak in the higher-frequency libration region is attributed
to intermolecular correlations rather than to locally stiffened molecular motions.

Figure \ref{fig:SFG_self} also compares the distinct-correlation spectra 
calculated using different values of the intermolecular distance cutoff $r_c$.
For this analysis, the summation over $j$ in the second term of Eq. \eqref{eq:self} 
was restricted to molecular pairs satisfying $r_{ij}$ < $r_c$, 
where $r_{ij}$ is the center-of-mass distance between molecules $i$ and $j$.
Note that $r_c$ restricts only the molecular pairs entering the distinct correlation 
in Eq. \eqref{eq:self}, while the induced optical properties retain the full 
long-range dipole-induced-dipole coupling.
Around $\sim$200 \cm, the intermolecular correlations 
are primarily governed by relatively nearby molecules within a 6 \AA{} radius, 
corresponding to the second hydration shell. 
In contrast, the librational region is sensitive to long-range correlations 
extending to at least 13 \AA; 
inclusion of correlations beyond 6 \AA{} shifts the spectral peak 
toward higher frequencies by up to $\sim$100 \cm. 
Because the interfacial region is only $\sim$6 \AA{} thick, 
these long-range correlations necessarily contain a substantial 
lateral component parallel to the interface.
This lateral extent is compatible with the laterally connected HB network 
described in Section \ref{sec:structure}.
The participation-ratio profile (Figure \ref{fig:vdos_ipr}c) provides further 
qualitative support for these longer-range intermolecular correlations,
showing that the modes at $\sim$800 \cm{} are more delocalized than those at $\sim$200 \cm. 
Although such extensive delocalization in higher-frequency modes may seem counterintuitive, 
this behavior is in line with dielectric spectroscopy simulations and hyper-Raman scattering 
experiments suggesting the existence of long-range, 
phonon-like optical modes in liquid water.\cite{Elton2016,Shelton2023,Shelton2024}
Based on our present results, there is little evidence for increased vibrational 
stiffness, making it difficult to justify the interpretation of "ice-like" stiff 
intermolecular motions at the interface. 
Rather, the observed high-frequency shift may indicate that the non-local collective 
vibrational character of liquid water persists at the air–water interface, 
but is modified by the interfacial HB network and reflected in the librational 
SFG response.

\begin{figure}[h]
\centering
  \includegraphics[width=9cm]{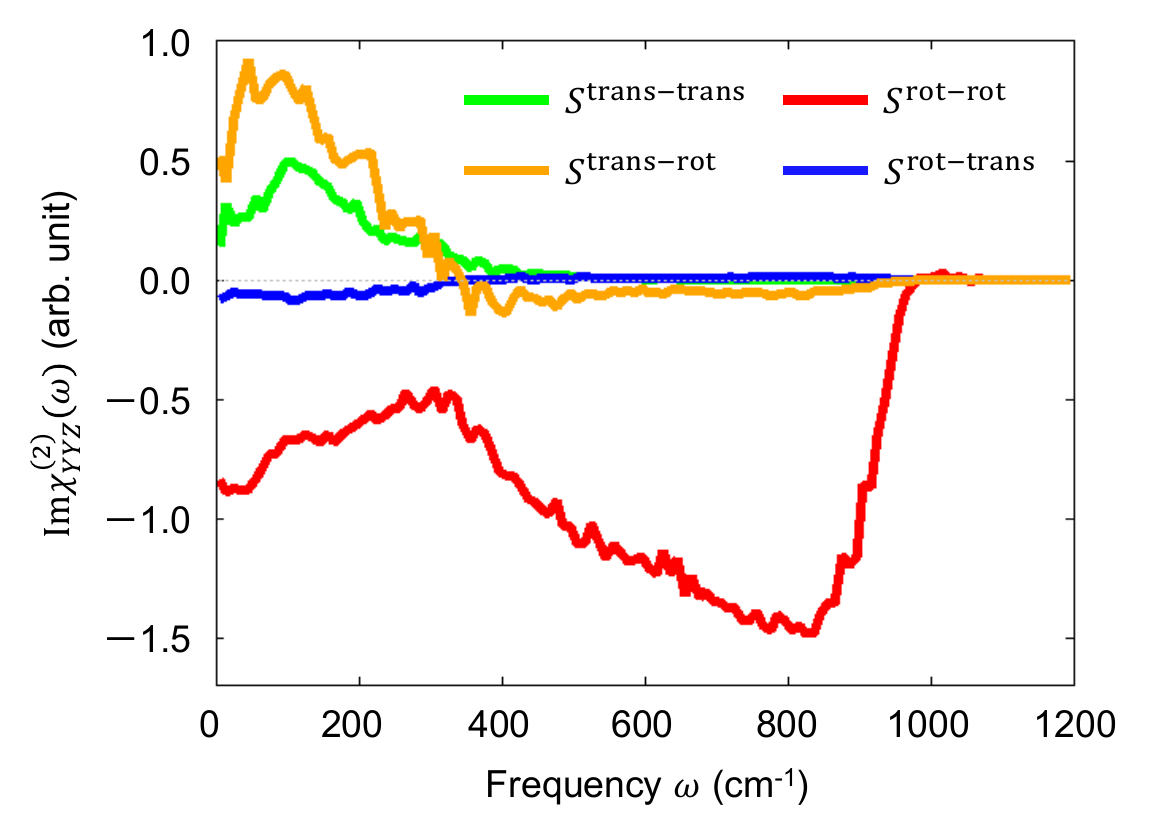}
  \caption{
   Decomposition of the SFG spectrum into the purely translational
   $S^{\mrm{trans}\tm{-}\mrm{trans}}$ (green), 
   purely rotational $S^{\mrm{rot}\tm{-}\mrm{rot}}$ (red),
   and cross $S^{\mrm{trans}\tm{-}\mrm{rot}}$ (orange)
   and $S^{\mrm{rot}\tm{-}\mrm{trans}}$ (blue) contributions. 
 } \label{fig:SFG_trans} 
\end{figure}

\textit{\textbf{Contributions from Translational and Rotational Motions.}}\\
As with the VDOS,
the SFG spectrum can be decomposed into translational and rotational 
components, as follows:
 \begin{align}
  \mrm{Im}\chi^{(2)}_{YYZ} (\omega) &\approx S^{\mrm{trans}\tm{-}\mrm{trans}}(\omega) 
	              + S^{\mrm{rot}\tm{-}\mrm{rot}}(\omega)  \nonumber \\
		      &\qquad + S^{\mrm{trans}\tm{-}\mrm{rot}}(\omega) 
		      + S^{\mrm{rot}\tm{-}\mrm{trans}}(\omega), \nonumber \\[8pt]
 S^{k\tm{-}l}(\omega) &= \frac{\pi}{\omega} \left \langle  
               \sum_m^{6N} 
	       \left( \frac{\partial \Pi_{YY}}{\partial q_m} \right)_{k}
	       \left( \frac{\partial M_{Z}}{\partial q_m} \right)_{l}
               \delta(\omega - \omega_m)
               \right\rangle, \nonumber \\
	       &k, l = \mrm{trans} \ \ \mrm{or} \ \ \mrm{rot}.
\label{eq:trans_rot}
\end{align}
Since the SFG spectrum reflects the fluctuations in the dipole 
moment and polarizability of the entire interfacial system, 
two cross-correlation terms between translational and rotational motions 
($S^{\mrm{trans}\tm{-}\mrm{rot}}$ and $S^{\mrm{rot}\tm{-}\mrm{trans}}$ 
in Eq. \eqref{eq:trans_rot}) emerge. 
The subscripts $k$ and $l$ attached to the derivatives specify 
whether the translational or rotational components are displaced 
in evaluating the corresponding mode derivatives.
The computational details of this decomposition are described in \SI.
These decomposed spectra are shown in Figure \ref{fig:SFG_trans}. 
In the frequency region above $\sim$350 \cm, the SFG spectrum is found to be 
formed almost solely by rotational motions 
($S^{\mrm{rot}\tm{-}\mrm{rot}}$; red line). 
This is consistent with the characterization of the VDOS profile.

Given the correspondence between the SFG and VDOS profiles at higher frequencies,
one might expect that the other prominent peak of 
the total SFG spectrum at 95 \cm{} arises predominantly 
from translational motions.
Indeed, the $S^{\mrm{trans}\tm{-}\mrm{trans}}$ term (green line) 
makes a clear positive contribution at this frequency.
However, contrary to a purely translational picture, our analysis shows 
that the rotational motions are also involved in the 95 \cm{} peak.
This can be understood by the amplification of a minor rotational 
component by the optical response properties, as mentioned above.
In particular, we find a significant positive contribution from 
the $S^{\mrm{trans}\tm{-}\mrm{rot}}$ cross-correlation term 
(orange line), 
whereas the $S^{\mrm{rot}\tm{-}\mrm{rot}}$ term makes a substantial 
negative contribution at this frequency.    
This non-zero $S^{\mrm{trans}\tm{-}\mrm{rot}}$ contribution reflects 
the dynamical coupling between translational and rotational motions 
as discussed in Section \ref{sec:vdos}.
By contrast, the $S^{\mrm{rot}\tm{-}\mrm{trans}}$ cross-correlation 
is quantitatively negligible owing to the combined effect that translational 
motions leave the molecular dipole moment unchanged and rotational motions 
induce only a small change in the molecular polarizability.
Thus, the three non-negligible contributions give rise to the net 
positive peak through a delicate balance, 
indicating that the 95 \cm{} peak cannot be attributed to a single 
type of molecular motion.

\subsection{Molecular-Level Assignment of SFG Spectral Features} \label{sec:origin}
Having characterized the correlation and dynamical contributions to the SFG spectrum, 
we identify the molecular environments contributing to the major spectral features at
$\sim$95, 435, and 825 \cm.
To this end, we resolve these features according to the depth, HB pattern, and orientation 
of the contributing water molecules.
The contribution to \Imchitwo{} from specific molecules characterized by the variable
$\tb{x}$ is described as
\be \label{eq:origin}
\begin{aligned}
 \mrm{Im}\chi^{(2)}_{YYZ}(\tb{x};\omega) &= \frac{\pi}{\omega} \Biggl \langle
  \sum_m^{6N}\sum_{i,j}^{N_{\mrm{int}}}\frac{\partial \alpha_{YY,i}}{\partial q_m}
                                       \frac{\partial \mu_{Z,j}}{\partial q_m} \\
				&\qquad \times \delta_{\{i,j\}}(\tb{x})\delta(\omega - \omega_m)
				       \Biggr \rangle,     \nonumber
\end{aligned}
\ee
\be \label{eq:delta_ij}
  \delta_{\{i,j\}}(\tb{x}) = \frac{1}{2}\{ \delta(\tb{x}-\tb{x}_i) + \delta(\tb{x}-\tb{x}_j)\}.
\ee
The function $\delta_{\{i,j\}}(\tb{x})$ counts half of the contribution from 
a molecular pair $(i, j)$ for each molecule characterized by $\tb{x}$; 
thus, the full pair contribution is counted when both molecules have the same $\tb{x}$.
The variable $\tb{x}$ represents either the depth $d$, the HB pattern 
$(h_d, h_a)$ ($h_d$ and $h_a$ denote the numbers of donated and accepted HBs, 
respectively), or the orientation $(\theta_1, \theta_2)$ of the water molecules.
We analyze $d$, ($h_d$, $h_a$), and ($\theta_1$, $\theta_2$) independently 
rather than constructing their joint multidimensional distribution.
This independent treatment provides a simpler interpretation of the dominant 
characteristics of the contributing interfacial water populations.

\begin{figure}[h]
\centering
  \includegraphics[width=9cm]{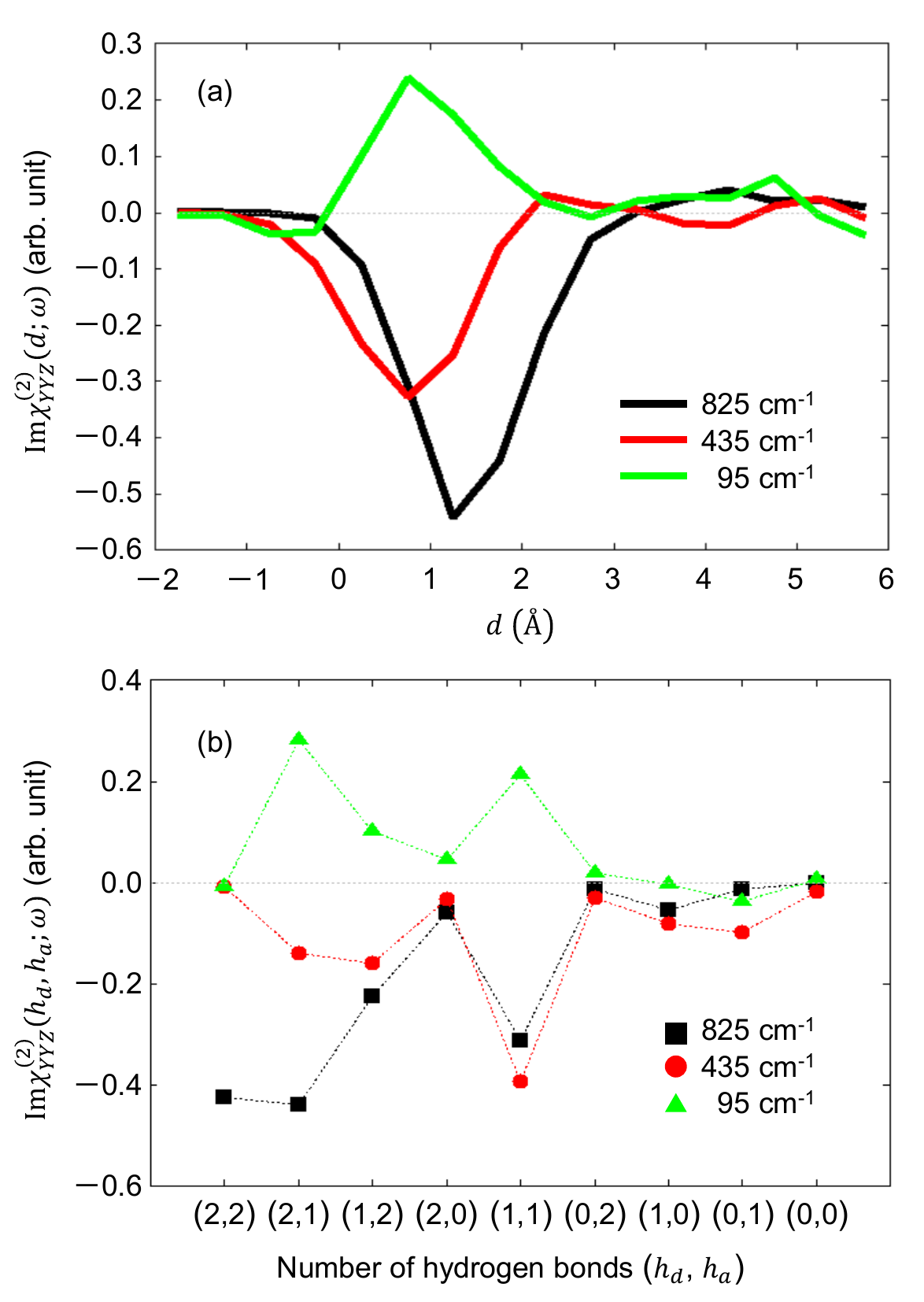}
  \caption{
   (a) Depth-resolved and (b) hydrogen-bonding pattern-resolved contributions 
   to \Imchitwo{} at 825 (black), 435 (red), and 95 (green) \cm.
   The depth-resolved intensities in panel (a) were evaluated using a bin width of 0.5 \AA.
 } \label{fig:SFG_origin_d_h} 
\end{figure}

\begin{figure*}
\centering
  \includegraphics[width=16cm]{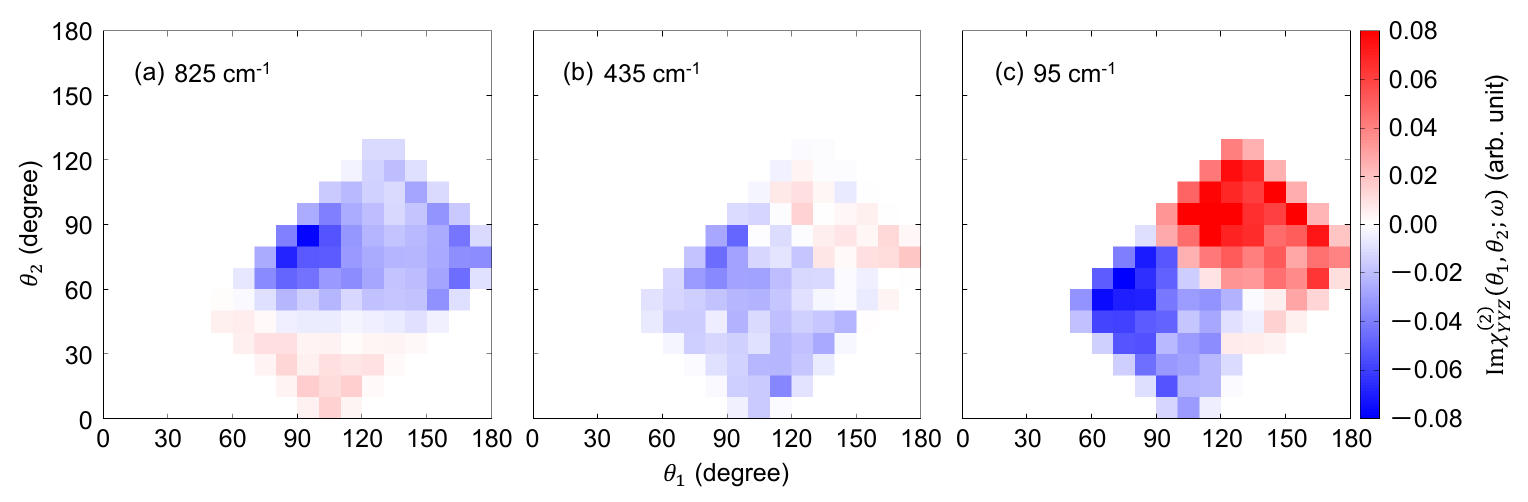}
  \caption{
   Orientation-resolved contributions to \Imchitwo{} at (a) 825, (b) 435, and (c) 95 \cm
   as a function of $\theta_1$ and $\theta_2$. 
   A bin width of 10$^{\circ}$ is used for both $\theta_1$ and $\theta_2$.
   The red and blue colors represent positive and negative spectral contributions, 
   respectively.
 } \label{fig:SFG_origin_orient} 
\end{figure*}
We first analyze molecular contributions to the negative peak at 825 \cm. 
The black line in Figure \ref{fig:SFG_origin_d_h}a shows its depth-resolved 
contributions. 
We find that this 825 \cm{} peak is predominantly attributed to the water 
molecules located in the primary region below the instantaneous interface 
($d$ $\sim$1--2 \AA, represented as the green molecules in Figure \ref{fig:snapshot}). 
As illustrated in Figure \ref{fig:rho_d}, water molecules in this depth range 
typically form three or four HBs.
Among the corresponding HB patterns, the ($h_d$, $h_a$) = (2, 1) and (2, 2) 
patterns contribute prominently to the peak at 825 \cm{} 
(Figure \ref{fig:SFG_origin_d_h}b).
Figure \ref{fig:SFG_origin_orient}a shows the orientation-resolved 
contributions to the 825 \cm{} peak as a function of $\theta_1$ and $\theta_2$. 
The orientations that prevail in this depth region, 
namely the parallel and H-down orientations (see Figure \ref{fig:orientation}d),
make substantial contributions to this peak.
Among these, the parallel orientation is particularly prominent 
in the librational response. 
Notably, this orientation is only partially probed in the OH-stretching region.
\cite{Pezzotti_HBnetwork}
Therefore, we suggest that the 825 \cm{} peak is mainly associated with water molecules 
in the $d \sim$1--2 \AA{} region; independently, the HB- and orientation-resolved analyses 
highlight the (2, 1) and (2, 2) HB patterns and parallel orientation, respectively.

We now shift our focus to the negative shoulder at 435 \cm. 
The red line in Figure \ref{fig:SFG_origin_d_h}a shows its depth-resolved 
contribution. 
Our result shows that this shoulder is primarily formed by water molecules 
in a shallower interfacial region ($d$ $\sim$0--1.5 \AA, 
orange molecules in Figure \ref{fig:snapshot}) 
than the region contributing to the 825 \cm{} peak.
Consistent with this shallower location, the HB coordination is also lower:
molecules with the ($h_d$, $h_a$) = (1, 1) HB pattern contribute
strongly to this shoulder, while the contributions from the (2, 2) and (2, 1) patterns 
are substantially smaller than those at 825 \cm{} (Figure \ref{fig:SFG_origin_d_h}b). 
This is qualitatively corroborated by the HB-resolved density profile
(Figure \ref{fig:rho_d}), which shows the peak for $h = 2$ at $d$ $\le$ 1 \AA. 
Figure \ref{fig:SFG_origin_orient}b shows the orientation-resolved 
contributions at 435 \cm.
The contributions are distributed over a relatively broad range of orientations, 
without a single orientation being clearly dominant.
Overall, the 435 \cm{} shoulder is associated with lower-coordination water 
molecules in the shallow interfacial region just below the instantaneous interface.

We next turn our attention to the positive peak at 95 \cm. 
The green line in Figure \ref{fig:SFG_origin_d_h}a shows its depth-resolved 
contributions, 
which demonstrates that this peak originates predominantly from water molecules 
located slightly beneath the instantaneous interface (0.5 \AA{} < $d$ < 1.5 \AA). 
This depth range substantially overlaps with that contributing to the 435 \cm{} shoulder. 
However, the HB-resolved contributions are more diverse:                                              
the (2, 1) pattern provides a significant positive contribution, 
while clear negative contributions also arise from the (1,1) and (0,1) patterns.
These results indicate that the 95 \cm peak arises from competing contributions
from water molecules with different HB coordinations, 
which may be related to the delicate balance among the different dynamical 
contributions discussed in Section \ref{sec:SFG}.
The orientation-resolved analysis (Figure \ref{fig:SFG_origin_orient}c) shows 
substantial contributions over broad regions of both H-down and H-up orientations, 
including orientations roughly parallel to the interface. 
These contributions largely cancel each other in the net SFG response at 95 \cm.
As at 435 \cm{}, no single orientation is clearly dominant.
Based on the above results, we suggest that the 95 \cm{} peak is associated 
primarily with water molecules located just beneath the instantaneous interface 
and receives substantial contributions from a broad range of molecular orientations.

We further examine to what extent the sign of the intermolecular vibrational 
SFG spectrum can be related to the molecular orientation of interfacial water. 
In particular, Figure \ref{fig:SFG_origin_orient}c shows that 
positive and negative contributions at 95 \cm{} are broadly associated with 
H-down and H-up orientations, respectively. 
However, the contribution in each ($\theta_1$, $\theta_2$) bin 
in Figure \ref{fig:SFG_origin_orient} reflects both the number of molecules occupying 
that bin and their average spectroscopic contribution per molecule.
To separate these two effects, we normalized the orientation-resolved contributions 
by the orientational population shown in Figure \ref{figS:orient_pop}, 
yielding the per-molecule contribution maps in Figure \ref{figS:per_mol}. 
The overall patterns of the per-molecule maps are qualitatively similar to 
those of the population-weighted maps in Figure \ref{fig:SFG_origin_orient}, 
indicating that the orientation dependence of the spectral sign is largely 
retained even at the per-molecule level for all three features. 
In other words, these results show that the orientation-dependent sign pattern 
observed in Figure \ref{fig:SFG_origin_orient} is not primarily determined 
by the nonuniform orientational population.

Nevertheless, population weighting can influence the net spectral sign, 
and the extent of this influence differs among the three spectral features.
For the 825 \cm{} peak, broad regions of orientational space exhibit 
negative contributions even at the per-molecule level, 
indicating that the negative sign reflects the per-molecule spectroscopic 
response rather than simply the high population 
of particular orientations. 
A similar tendency is observed for the 435 \cm{} shoulder, 
although its orientational dependence is weaker than that of the 825 \cm{} peak. 
In contrast, for the 95 \cm{} peak, the per-molecule map contains positive 
and negative regions of comparable magnitude, with the boundary between 
the positive and negative contributions approximately coinciding with 
the H-up/H-down boundary at $\theta_1 + \theta_2 = 180^{\circ}$. 
This correspondence should be interpreted as a statistical tendency 
rather than a one-to-one relationship between molecular orientation and 
spectral sign:
each orientational bin represents an average over molecules and configurations, 
and even within the H-down and H-up populations, individual molecules can 
contribute with either sign.
Consequently, the net spectral sign is particularly sensitive to 
the population balance between H-down and H-up orientations.
Among the three intermolecular spectral features examined here, 
the 95 \cm{} peak is therefore particularly informative about the H-up/H-down 
population balance and may provide orientational information complementary 
to that obtained from the OH-stretching region. 
It is also noteworthy that, unlike the OH-stretching response, 
the relationship between molecular orientation and spectral sign at 95 \cm{}
involves substantial contributions from water molecules oriented roughly 
parallel to the interface.

\section*{Conclusions}
Using the INM analysis, we elucidated the molecular origins of 
the intermolecular vibrational SFG spectrum at the air–water interface.
We first revisited the structural and dynamical characteristics of interfacial water. 
The structural analysis showed the depth-dependent orientational distribution and 
the surface-parallel HB network, 
while the VDOS exhibited an overall shift toward lower frequencies compared with
that of bulk water. 
The latter finding indicates softer and less constrained dynamics 
at the interface than in the bulk.
We then analysed the SFG spectral features.
The calculated SFG spectrum exhibited the broad, intense negative band
spanning $\sim$400--950 \cm, containing the shoulder at $\sim$435 \cm{} and
the dominant peak at $\sim$825 \cm, and the relatively sharp positive 
peak at $\sim$95 \cm.  
The intense libration peak at 825 \cm{} is dominated by distinct (intermolecular)
correlations of rotational motions.
These correlations also account for its high-frequency shift 
of approximately 170 \cm{} relative to the corresponding IR peak. 
Interestingly, they include a long-range component extending to at least 13 \AA, 
suggesting the presence of non-local librational correlations 
with a substantial lateral component.
This picture is consistent with a laterally connected HB network at the air–water interface.
The shoulder at 435 \cm{} primarily arises from the self-correlation component 
of rotational motions.
This feature corresponds to the libration peak in the VDOS at $\sim$520 \cm,
but appears at a lower frequency due to weighting 
by the optical-response properties.
At 95 \cm, the SFG response involves substantial contributions from 
rotational motions despite their minor contribution to the VDOS at this frequency.
This unexpectedly large rotational contribution reflects 
both the amplification by the optical-response properties 
and the translational–rotational coupling of the interfacial modes
in the HB stretching and bending regions.
Consequently, the 95 \cm{} peak emerges from a delicate balance among 
translational, rotational, and their cross-correlation contributions.

Depth-, hydrogen-bond-, and orientation-resolved decompositions further
provided molecular-level assignments of the three spectral features. 
First, the negative peak at 825 \cm{} is mainly associated with 
the $d \sim$1--2 \AA{} region and high HB coordination, 
with a substantial contribution from the parallel orientation.
Second, the negative shoulder at 435 \cm{} is characterized by
contributions from the shallow interfacial region ($d \sim$0--1.5 \AA) 
and by lower HB coordination, with no single molecular orientation 
being clearly dominant.
Finally, the positive peak at 95 \cm{} mainly involves water molecules 
just beneath the interface ($d \sim$0.5--1.5 \AA) and
receives contributions from a diverse set of HB patterns and a broad range 
of molecular orientations. 
Population normalization further showed that, although the orientation 
dependence of the spectral sign is largely retained even at the per-molecule 
level, population weighting can still influence the net spectral sign
differently among the three spectral features.
The 825 and 435 \cm{} features remain predominantly negative, 
whereas positive and negative contributions at 95 \cm{} are more balanced 
and broadly associated with H-down and H-up orientations, respectively. 
Consequently, the sign of the 95 \cm{} peak is particularly sensitive 
to the H-up/H-down population balance and may provide orientational 
information complementary to that from the OH-stretching region.

We anticipate that these findings will provide a useful basis for 
interpreting future experimental intermolecular vibrational SFG spectra 
at the air–water interface and for advancing our understanding of 
the underlying intermolecular vibrational dynamics.

\section*{Author contributions}
Masaki Kondo: Investigation (lead); 
Visualization (lead); 
Writing - original draft (lead). 
Taichi Inagaki: Investigation (equal); 
Conceptualization (lead); 
Funding acquisition (equal); 
Project administration (lead); 
Supervision (equal); 
Writing - review \& editing (equal).
Miho Hatanaka: Funding acquisition (equal);
Supervision (equal); 
Writing - review \& editing (equal).

\section*{Conflicts of interest}
The authors declare no potential conflict of interests.

\section*{Data availability}
The data supporting this article have been included as part of the Supplementary Information.

\section*{Acknowledgements}
This work was supported by JSPS KAKENHI Grant Numbers JP21K14723 
and JP25K08562 to T.I. and by JST SPRING, Japan Grant Number JPMJSP2123 to M.K. 
The calculations were partly carried out at the Academic Center 
for Computing and Media Studies (ACCMS) at Kyoto University 
and at Research Center for Computational Science, Okazaki, Japan 
(Projects: 23-IMS-C058, 24-IMS-C057, 25-IMS-C058, and 26-IMS-C057).
The authors thank Professor Shinji Saito for valuable discussions on 
the computational results and for his encouragement.
Molecular figures were created with Visual Molecular Dynamics (VMD).\cite{VMD}





\bibliography{references} 
\bibliographystyle{apsrev4-2}
\end{document}